# Secondary electron imaging of materials reactions at elevated pressure by transmission electron microscopy using a semi-open gas cell

Hanglong Wu,[1]* Prabhat K. Jandhyala,[2] Paul A. Miller,[1] Andrzej Żak,[1,3] Yeji Kim,[1] Polina Anikeeva,[1] Stas Dogel,[4] and Frances M. Ross[1]*

[1] *Department of Materials Science and Engineering, Massachusetts Institute of Technology, Cambridge, Massachusetts 02139, United States*

[2] *Advanced Materials and Microsystems Group, MIT Lincoln Laboratory, 244 Wood Street, Lexington, Massachusetts 02421, United States*

[3] *Wroclaw University of Science and Technology, Faculty of Chemistry, Institute of Advanced Materials Wybrzeże Wyspiańskiego 27, Wroclaw 50-370, Poland*

[4] *Hitachi High-Tech Canada, Inc., 89 Galaxy Blvd. Suite 14, Toronto, Ontario M9W 6A4, Canada*

**Correspondence to:*

Hanglong Wu: *hanglong@mit.edu* Frances M. Ross: *fmross@mit.edu*

**KEYWORDS:**

Environmental TEM, Secondary electron imaging, in situ gas reaction, iron redox

# Abstract

High resolution imaging of materials reactions in a gas environment is a powerful tool for understanding the atomic level details of processes ranging from catalysis and corrosion to semiconductor processing. Environmental scanning transmission electron microscopy (ESTEM) with secondary electron (SE) imaging tracks the evolution of surface features with precision, but operates only at low gas pressures. Here we describe and demonstrate a “semi-open” gas cell design that enables simultaneous SE and STEM imaging at pressures approaching atmospheric. By delivering gas close to a sample placed directly beneath a small aperture, we achieve an enhancement in pressure estimated at five orders of magnitude at the sample position compared to the far-field pressure in the microscope column, assessed through a combination of simulations and gas flow measurements. For hematite reduction in hydrogen and magnetite oxidation in oxygen, we observe phenomena that do not occur at lower pressures. We suggest that the extended pressure range reaches transformations that are inaccessible to conventional low-pressure ETEM, offering a detailed visualization of processes under environments that more closely replicate real-world conditions.

# Introduction

Materials typically undergo evolution of their surface morphology, structure and composition when exposed to reactive gases at elevated temperatures. Such surface changes, including passivation, corrosion, reconstruction and faceting, play an important role in governing gas-solid reaction kinetics, mass transport, stability, and materials properties relevant to applications in catalysis, electronics, energy and environmental systems.(1-4) Directly monitoring surface transformation processes under realistic gas conditions with good spatial and temporal resolution is therefore a powerful tool for understanding reaction mechanisms and structure-property relationships during gas-solid reactions.(5-9)

Surface-sensitive, three-dimensional topographic information can be obtained through the use of secondary electron (SE) imaging.(10-13) Atomic resolution is possible in SE if the measurements are carried out in a scanning transmission electron microscope (STEM) that is equipped with an SE detector; the resolution arises from the reduced interaction volume when SE imaging is carried out on samples that are thin enough for STEM.(14-17) Use of the SE signal in an environmental STEM (ESTEM) is therefore particularly powerful, since the sample can be heated and exposed to gas during imaging. This SE+ESTEM technique enables simultaneous acquisition of complementary information - surface morphology from SE and bulk information from transmitted electrons - under controlled conditions of temperature and gas environment. SE+ESTEM has demonstrated unique advantages for characterizing processes relevant to catalysis,(15-19) planetary science,(20, 21) two-dimensional (2D) materials(22) and nanomechanics.(23) However, SE+ESTEM is not suited for measurements under the near-atmospheric pressures required to replicate many real-world processes. This is because the gas delivered to the sample flows into the microscope column which can accommodate only low pressures, with a maximum typically limited to tens to thousands of Pa depending on instrument design.(15, 24) The pressures attainable at the sample in this “open cell” configuration are therefore several orders of magnitude lower than those used in many technologically-relevant reactions, such as those relevant to industrial catalysis. Optimization of gas delivery by use of a nozzle directing the flow closely onto the sample(25) can increase the local maximum pressure attainable, but does not bridge the gap to achieving SE+ESTEM at atmospheric pressure.

To overcome the pressure constraints on open cell ETEM, a successful strategy is the use of a closed gas cell. Here, the gas is confined between two electron-transparent silicon nitride ($Si_xN_y$) membranes(26, 27) and does not enter the microscope column. Gas pressures in the closed cell can reach tens of bars, enabling experiments in realistic reaction environments.(28-31) However, the nature of the closed cell, specifically the presence of the top window, blocks SE signals from reaching the SE detector, preventing SE imaging of surface morphology.(15) For certain conductive samples, an indirect approach of secondary electron e-beam-induced current (SEEBIC) imaging uses a transimpedance amplifier for signal collection to recover tomographic information by measuring the current of positive charged holes left behind by emitted SE.(14, 32-35) But a more universal and direct approach is to use a closed gas cell with a microscale aperture in one of the windows. The SE signal can then travel through the aperture into the detector while the associated gas leakage into the column can be limited by choosing a small aperture size. The use of a closed cell with a microscale aperture is a strategy common in environmental scanning electron microscopy (ESEM): here, pressure-limiting apertures, often arranged in series with intermediate, differently pumped volumes, are widely used to maintain high gas pressure around the specimen while preserving high vacuum in the electron-optical column.(15) The pressure near the sample is further increased by localized gas delivery through a microinjector.(36) Similar principles have also been applied to aperture-based environmental cells in conventional SEM, where gas is supplied directly into a confined volume surrounding the specimen.(37) Translating these ideas to ETEM, an orifice-bearing lid that partially encloses the sample region has enabled pressure of up to 400 Pa at the sample while maintaining the column pressure below 2 Pa.(25, 38) Here, we build on these approaches by delivering gas directly into the micrometer-scale gap between two chips in a closed cell that is modified with an orifice in the top chip to restrict gas leakage into the TEM column. Combined with the ETEM differential-pumping system, this configuration enables elevated gas pressures at the sample surface through microscale gas confinement. We refer to this configuration as a semi-open gas cell.

We describe, model and demonstrate the semi-open gas cell to show that it enables practical high-pressure SE imaging in an ETEM. By combining experimental measurements with COMSOL simulations, we show that a range of gas flow conditions and cell geometry can increase the pressure at the sample by up to five orders of magnitude above the pressure in the ETEM column. This can be compared to open cell ETEM, with its nozzle gas delivery, which exposes the sample to only two orders of magnitude higher pressure than the column vacuum. The semi-open cell therefore represents two to three orders of magnitude benefit in pressure compared to conventional open cell ETEM. We demonstrate the capability of this imaging platform through observations of microstructural changes during two model reactions, hematite reduction in hydrogen and magnetite oxidation in oxygen. We show both reactions are accelerated in the semi-open gas cell, with onset at lower temperatures, compared with open cell ETEM experiments at the maximum pressure. The approach we describe is compatible with standard close cell equipment and therefore readily implemented in conventional instruments capable of SE+ESTEM. We discuss how the high-pressure, high-flux reaction environment enabled by the semi-open cell will offer expanded possibilities for experimental investigations, establishing a new technique to visualize surface-driven phase transformations inaccessible to conventional ETEM methods.

# Results and discussion

## Design of a semi-open gas cell for high-pressure SE imaging in environmental TEM

The semi-open gas cell is shown in Figure 1a and Figure S1. The closed gas cell design used for atmospheric pressure ETEM from which it is adapted is shown in Figure S2. In closed cell experiments, the sample is placed (usually on an inbuilt microheater element) on one of the pair of electron-transparent silicon nitride (SiN) windows (the lower, in our case). Gas is delivered through the gap between the top and bottom chips to form a high-pressure gas environment confined between the windows. The modification that creates the semi-open cell is to make a microscale opening in the top chip, directly opposite the sample, by etching from the back side with KOH. Secondary electrons generated at the sample surface escape through this orifice to be collected by the SE detector above the sample. The gas, meanwhile, is still delivered through the gap between the chips. Gas also escapes through the orifice but, as we describe below, the geometry of the cell creates a strong pressure differential across the orifice. A high pressure at the sample surface can therefore be achieved with a limited gas leak rate that maintains relatively low pressure above the cell and low vacuum pressure in the microscope column. Additional details are provided in a technical report.(39) This “far-field” column pressure, $P_\infty$, measured at a gauge some distance from the sample, is an important practical parameter. It imposes an upper allowable sample pressure in ETEM since it influences the pressure at the electron gun; column pressure is interlocked to microscope valves to protect the electron gun from damage at high pressures.

We performed semi-open gas cell experiments in an ETEM model HF5000-IS (Hitachi) equipped with an Everhart-Thornley detector in the column above the sample for simultaneous SE+ESTEM imaging. The semi-open cell aperture chip and heater chip with sample were placed in the manufacturer’s closed cell gas holder (Methods). When the chips are mounted in this holder, the orifice is aligned with the microheater circuit on the bottom chip, ensuring that the heated sample region is directly accessible for SE imaging through the opening. In the conventional closed-cell configuration of this holder, the delivery of gas to the gap between the chips takes place through holes etched into the bottom chip, connected to tubing along the holder body *via* O-ring seals. We used the same gas-delivery pathway in the semi-open cell (Figure S2), operating either at a fixed flow rate set by an upstream mass flow controller (MFC) or under constant inlet-pressure conditions maintained by an external gas-handling system (Hitachi GHS; see Methods). The far-field pressure was monitored in both operating modes, providing a common reference for comparing the corresponding gas flow rates and inlet pressures.

Figure 1b demonstrates high-pressure SE imaging enabled by this semi-open cell. Gases, including forming gas (5% $H_2$ in $N_2$) and $O_2$, were introduced under either constant inlet pressures or fixed flow rates. The square orifice in the top chip and the microheater on the bottom chip are visible when imaged at inlet pressure 10 kPa. Sample features remain distinguishable even near the orifice edge, indicating that SE signals generated near the orifice boundary are detectable with minimal shadowing effects. When we control gas flow rather than pressure, similar imaging performance (Figure S3) was observed. Here, the flow rate is 1-3 standard cubic centimeter per minute (sccm), corresponding to a simulated sample-surface pressure of 2-5 kPa as we show below.

To quantify the pressure enhancement achieved by the semi-open cell, we simulate the sample-surface pressures as a function of gas flow rate. Figure 1c and Figure S4 compare these pressures with the measured microscope column (far-field) pressure and the pressure at the sample estimated for a conventional ETEM open cell. In the ETEM open cell, gas is delivered through a nozzle installed in the microscope column, with its tip ~3 millimeters from the sample. The same MFC was used for both configurations, with a two-way valve directing gas either to the nozzle or to the semi-open cell. This allows direct comparisons at identical flow rates. The simulations, which are described and experimentally validated in the following section, show sample-surface pressures ~5 orders of magnitude higher in the semi-open cell compared to the far-field pressure, with ~3 orders of magnitude enhancement compared to the ETEM open cell.

We illustrate the effect of this pressure enhancement on reaction behavior by showing hematite reduction in forming gas under identical temperature and gas flow conditions in both configurations (Figure 1d). These experiments show that surface deoxidation and terrace formation take place more quickly and at lower temperatures in the semi-open cell than in the ETEM open cell configuration. These observations are consistent with the substantially higher local gas pressures expected in the semi-open cell, even at the same flow rate. We describe the reaction dynamics in more detail below.

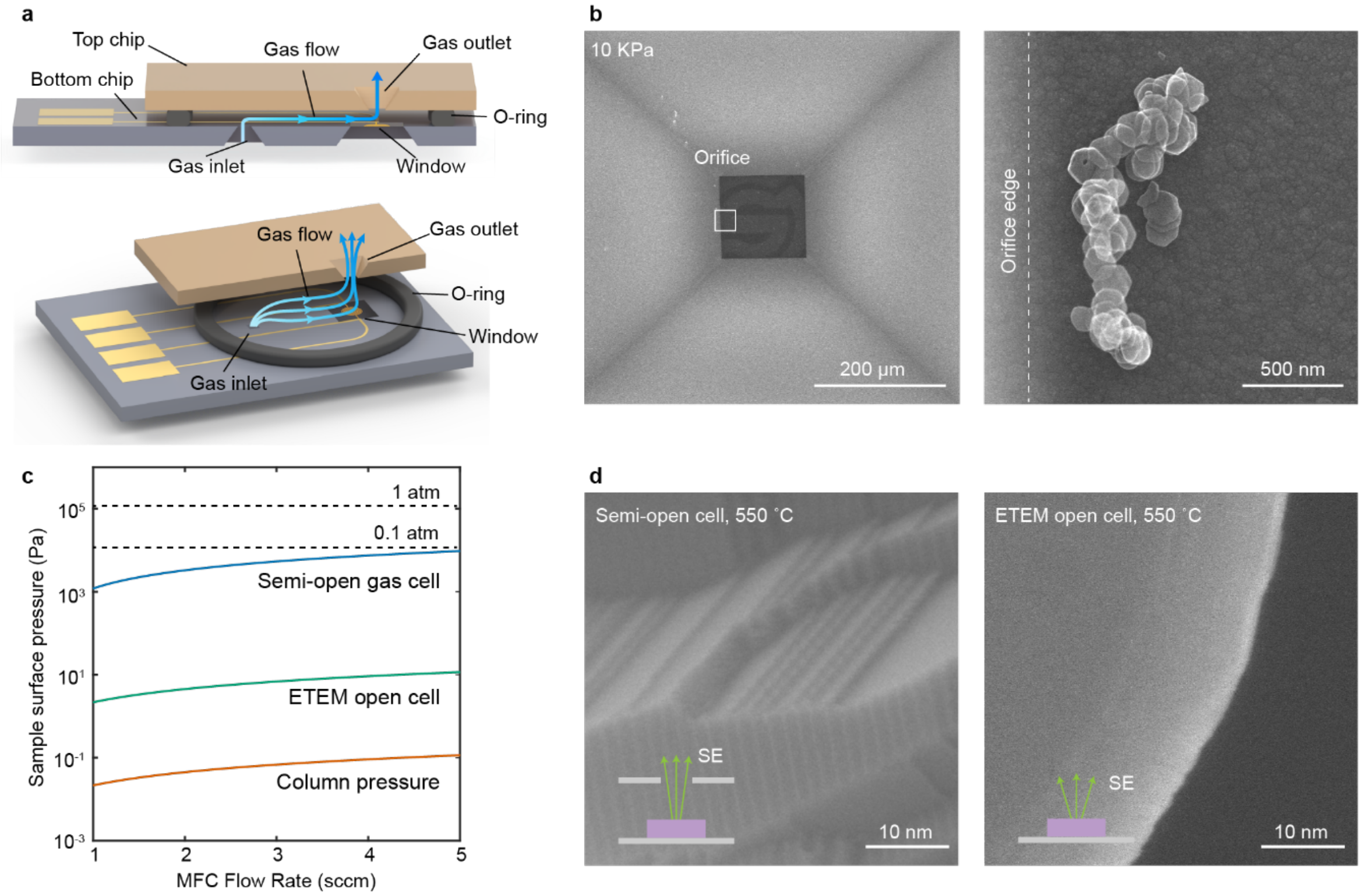

**Fig.1 Semi-open gas cell design.** (a) Proposed semi-open gas cell configuration for high-pressure SE imaging in E-STEM. Gas enters the confined channel between the top and bottom chips through a gas inlet in the bottom chip and exits through an orifice in the top chip, as indicated by the blue arrow. (b) SE imaging of the semi-open gas cell under a constant $O_2$ inlet pressure of 10 kPa. Left: low-magnification SE image showing the top-chip orifice and the underlying microheater on the bottom chip. Right: SE image of iron oxide nanoplates near the orifice edge, corresponding to the region outlined by the white box in the left image. (c) Comparison of sample-surface pressures as a function of mass flow controller (MFC) flow rate in the semi-open gas cell and conventional ETEM open cell. For the semi-open cell, the sample-surface pressures were determined using COMSOL simulations combined with experimental validation. For the ETEM open cell, sample-surface pressures were estimated to be two orders of magnitude higher than the far field (ETEM column) pressure, based on a previously reported specimen-to-column pressure ratio for the same ETEM instrument.(40) The column pressure was measured using a full range vacuum gauge mounted in the ETEM column. (d) Comparison of surface morphological evolution during iron oxide reduction at 550 °C in the semi-open gas cell (left) and ETEM open cell (right). Both experiments were performed under 5% $H_2$ in $N_2$ at the same flow rate of 1 sccm. Estimated sample surface pressures are ~2 kPa and ~2 Pa, respectively.

## Estimating pressure at the sample surface in the semi-open cell

The key parameter of the semi-open gas cell is the local pressure at the sample surface. To quantify the local pressure, it is useful to first consider the entire pathway of gas through the apparatus. Gas is supplied to the sample holder tubing using a mass flow controller (MFC) set to a fixed input flow rate. The alternative configuration with a fixed inlet pressure is discussed separately. Gas flows through the tubing and connectors and into the narrower channel between the chips, which has a smaller cross section than the tubing. It then flows across the sample and exits through the orifice, passing through the back-etched opening defining the orifice and the channel through the silicon wafer, and into the column vacuum where it is removed by the microscope vacuum pumps. For open cell experiments the situation is simpler, with the MFC supplying gas to tubing which terminates at a nozzle. In either case, the MFC increases the input pressure until the gas flow through this series of constrictions equals the flow rate selected by the user (for example, 1 sccm).

In a simplified analogy to electrical current flowing through a series of different resistances, gas flow through the semi-open gas cell is governed by the flow resistance of different regions, with larger pressure drops across regions with smaller cross sections. Most importantly, the small outlet orifice acts as a major flow restriction, leading to a large pressure differential between the confined sample regions and the microscope column. Under these conditions the gas can reach choked flow conditions at the orifice, followed by supersonic expansion into the microscope column. An important consequence is that, if the same MFC setting is used to deliver gas to the semi-open cell and the conventional open-cell nozzle, the far-field column pressure measured by a vacuum gauge several centimeters from the sample will be the same for both, but the pressure at the sample will differ. Figure S4 confirms that the far field pressure, $P_\infty$, increases approximately linearly with gas flow rate in both configurations, with nearly identical slopes over typical MFC flow rates. This indicates a similar downstream pumping response over the investigated flow range in both configurations, but the additional flow restriction imposed by the semi-open cell orifice causes pressure build-up near the sample.

Knowledge of the gas pressure at the sample-surface in the semi-open gas cell is essential for designing and interpreting gas-solid experiments.(25) However, accurate determination of the pressure at the sample is challenging because the entire system is too large and geometrically complex to simulate, and the only experimentally accessible parameters are the input MFC flow setting and the far field pressure. We therefore combine approximate calculations for the larger parts of the system (such as the delivery lines) with detailed simulations of the critical micrometer-scale geometry near the orifice. To constrain the simulations, we constructed a separate vacuum test chamber, a “microscope twin”, able to accommodate the sample holder (Figure S5). In this system the gas flow rate, vacuum pumping conditions, and pressure at the known gauge location can be characterized experimentally (see Supporting Information) and more readily compared with calculations. This setup also allowed us to use the MEMS chip as a Pirani-type gauge,(25) enabling independent validation of the simulated sample-surface gas pressure and flow.

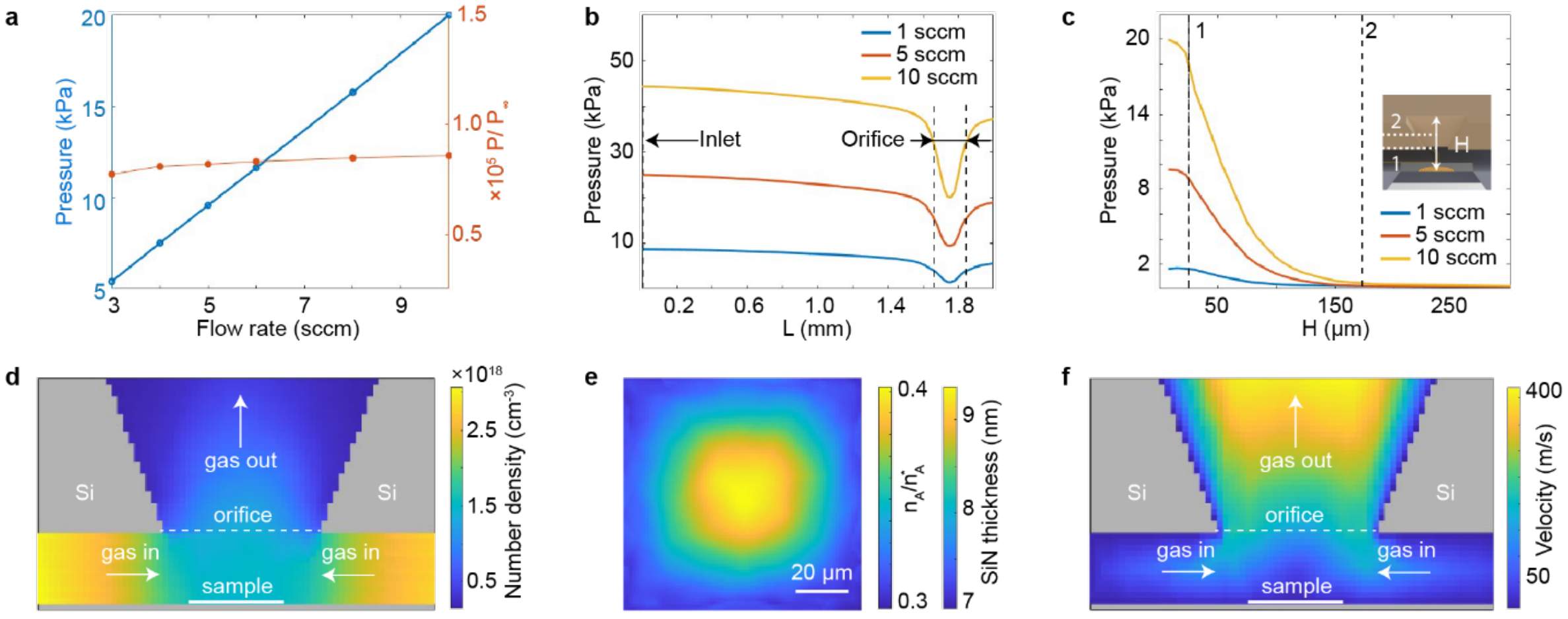

**Fig. 2 Sample-surface gas pressure analysis using COMSOL simulation.** (a) Sample-surface pressure, $P$, (left axis) and the corresponding normalized pressure, $P/P_\infty$, (right axis) as a function of MFC flow rates, where $P$ is defined as the pressure at the center of the sample surface, and $P_\infty$ is the far-field pressure measured by a vacuum gauge in the TEM column. $P/P_\infty$ remains ~constant with MFC flow rate. Orifice size: 90 μm. The complete pressure-flow-rate data over 1-10 sccm are provided in Figure S7 in the Supporting Information. (b) Horizontal pressure profiles along the channel at the bottom chip surface at three MFC flow rates. The left axis shows the gas inlet position. The dashed lines and arrows on the right indicate the position and width of the square outlet orifice in the top chip. (c) Vertical pressure profiles along the central axis of the outlet orifice at three MFC flow rates. Dashed line 1 marks the orifice surface, 25 μm above the sample surface. Dashed line 2 indicates the midpoint of the tapered orifice channel in the top chip, 150 μm above the sample surface. The inset shows a cross-sectional view of the cell, with corresponding arrows indicating the total height (H), which includes the channel height and the top-chip thickness (300 μm). (d) 2D gas particle density map for $O_2$ gas flow through a 90-μm orifice from the semi-open cell into the vacuum region of the TEM column at a MFC flow rate of 3 sccm. (e) 2D map of the normalized projected particle number density ($n_A/n_A^*$), obtained by integrating the gas particle density along the electron-beam trajectory through the semi-open cell. The two color bars indicate the normalized projected particle number density and the corresponding equivalent $Si_xN_y$ thickness, respectively. (f) Gas velocity map for $O_2$ gas flow at a MFC flow rate of 3 sccm. The channel height in (d) and (f), defined as the spacing between the orifice surface and bottom chip $Si_xN_y$ membrane, is 25 μm. Both panels show enlarged views of the channel, outlet orifice, and a portion of the back-etched region of the top chip. The corresponding full-field distribution and normalized (dimensionless) maps are provided in the Figure S6 in Supporting Information.

## COMSOL simulation of gas pressure and flow distribution

We performed fluid dynamics simulations using COMSOL Multiphysics (High Mach Number Flow, Laminar Module, see Methods) to understand the pressure distribution and gas-flow behaviors in the semi-open cell. The critical region of the model is illustrated in Figure S6. Gas enters the cell through inlet channels on the bottom chip, flows along a confined channel with a height of 25 μm, and exists through a square micro-orifice (90 μm in width) that separates the sample region from the downstream vacuum region. The simulations were performed using pressure and flow boundary conditions experimentally determined from the microscope twin and described in the Supporting Information.

We first examined the dependence of the sample-surface pressure ($P$) on the MFC flow rate (Figure 2a, Figure S7). The simulated sample-surface pressure increases approximately linearly with flow rate. This is consistent with the previously mentioned dependence of the measured microscope column pressure on flow rate that was described in Figure S4. At MFC flow rates of 3 and 10 sccm, the simulated pressure at the sample surfaces reaches ~5, and ~20 kPa, respectively. Also shown is the pressure amplification factor, defined as the ratio $P/P_\infty$, where $P_\infty$ denotes the far-field pressure in the TEM column measured by the microscope vacuum gauge at each MFC flow rate. This ratio is particularly important because the operating pressure range of an environmental electron microscope is constrained by the allowable column pressure. We find that the ratio $P/P_\infty$ remains approximately constant at ~8-9$\times 10^4$ regardless of flow-rate in the range of 3-10 sccm. Our conclusion is that the semi-open cell geometry used here creates a sample-surface pressure nearly five orders of magnitude higher than the far-field column pressure. We anticipate similar pressure enhancement to be achievable in other microscope platforms, although the amplification factor may depend on the pumping speed of the microscope vacuum system.

To better understand the local pressure around the sample, we investigated the pressure and velocity profiles as gas flows between the chips and out through the orifice (Figure 2b-f). In Figure 2d (calculated for $O_2$ at a flow rate of 3 sccm), the gas density decreases near the orifice region along the confined channel, followed by a shaper decline along the orifice axis, approaching the far-field gas density within the tapered opening of the top chip.

From this calculation, we extract the pressure at the bottom surface of the channel in Figure 2b. The pressure decreases by only a few kPa as gas flows between the chips towards the sample and orifice but drops by 50-70% on crossing the orifice region. The sample therefore experiences a range of pressures, higher near the edges of the viewing region. The values used in calculating pressure enhancement in Figure 1c are the minimum pressures at the center of the sample area.

The vertical pressure profile is important since the distribution of gas along the electron-beam trajectory causes electron scattering and potential resolution loss. The profile along the central axis of the orifice is shown in Figure 2c. It shows a rapid pressure decrease towards the far-field pressure within ~150 μm of the orifice surface for a range of flow rates. The vertical profiles allow us to calculate the projected gas particle number density along the beam path and convert into an effective gas thickness encountered by the incident electron beam during imaging. The results for a gas flow rate of 3 sccm are shown in Figure 2e. To provide a more intuitive measure, this figure also shows the projected gas density converted into an equivalent $Si_xN_y$ thickness. The projected gas density at the center of the imaging window corresponds to an equivalent $Si_xN_y$ thickness of ~9 nm at the center. Compared to the 50 nm $Si_xN_y$ window membrane present in a closed cell, this suggests that the gas introduces a relatively small additional scattering burden under these conditions. Near the orifice edge, the projected density is 15-40% lower than that near the center; thus, the sample experiences higher surface pressure and this pressure drops more quickly in the beam direction. We conclude that the edge of the orifice is therefore generally a better imaging location for a gas phase reaction, provided the chip design permits reliable temperature control at that location.

We finally consider the velocity of the flowing gas. Maps of velocity (Figure 2f, Figure S6) reveal significant acceleration of gas as it passes through the orifice into the low-pressure region. In particular, the simulated gas velocity at the sample surface on the bottom chip is an order of magnitude lower than that at the orifice surface. The gas accelerates further as it expands into the downstream vacuum region, reaching supersonic velocities within a few micrometers above the orifice surface. Consistent with the relatively low velocity at the bottom chip, the simulated temperature distribution (Figure S8) shows only a few kelvin changes at the sample surface, small relative to the operating temperature range (200-900 °C), indicating that the temperature at the sample can be well controlled by the microheater circuit. However, the accelerated gas flow downstream of the orifice leads to a significant temperature drop (> 100 K). These results suggest that, while the sample region maintains comparatively low gas velocities and high pressures, gas transport from the semi-open cell into the TEM column is dominated by pressure gradients and flow acceleration near the orifice.

## Experimental validation of calculated sample pressure

To support the sample-surface conditions predicted by the simulations described above, it is important to establish experimental validation. We therefore used two different and complementary approaches to establish an experimental connection between the supply pressure, flow rate and sample-surface pressure. Both approaches compared flow-rate controlled and pressure-controlled gas delivery but used either the far-field pressure in the microscope twin or the MEMS heater response. We show below that these measurements suggest a pressure range that is broadly consistent with the COMSOL predictions.

We first measured the far-field pressure, $P_\infty$, in the microscope twin, controlling the gas delivery first by the MFC flow rate (in sccm) and then by the gas supply pressure. Gas was delivered through the same holder and semi-open gas cell, and the microscope twin was continuously evacuated by a vacuum pump. Figure 3a shows that $P_\infty$ increases linearly with both flow rate and gas supply pressure. Matching the far-field pressure under these two operating modes enables us to identify corresponding flow rates and supply pressures. For example, a flow rate of 1 sccm produces the same $P_\infty$ as a gas supply pressure at 10 kPa.

Since the simulations suggest that the sample-surface pressure is ~10% lower than $P_{supply}$ under these conditions (Supporting Information), the sample-surface pressure at 1sccm is estimated to be ~9 kPa, and increases proportionally for other sccm settings.

We then carried out a separate set of experiments using the MEMS heater on the chip as a Pirani gauge, where gas pressure is detected via its effect on the heater temperature. We measured the heater response at different temperatures (RT-200 °C) under static gas conditions and under gas flow controlled by either MFC flow rate or supply pressure, with details and data shown in the Supporting Information. The heater power increases linearly with the temperature over this range, with a slope that depends on the gas conditions (Figure S9). We describe this behavior using by defining a parameter dP/dT, the slope of heater input power with temperature. Figure 3b compares the dependence of dP/dT on flow rate and gas supply pressure. The graph shows that the fitted curves approximately overlap, allowing flow rates and supply pressures to be correlated at the same heater responses. At 1 sccm, this comparison gives an equivalent $\mathrm{P_{supply}}$ of 13 kPa, corresponding to an estimated sample-surface pressure of ~11 kPa, ~30% higher than estimated from the far-field pressure measurement. We also note that even the lowest accessible flow rate can increase the heat loss from the heater compared with static gas (Figure S8).

The two approaches therefore give comparable results despite probing different aspects of the system: the far field pressure in the first measurement, and heat flow phenomena at the chip in the second measurement. Both methods indicate a sample-surface pressure ~5 times higher than the values predicated by the simulations. For example, at 1 sccm, the experiments suggest a sample surface pressure of 9-11 kPa whereas the simulation gives ~2 kPa. This discrepancy may reflect limitations of the simulated assumptions or uncertainties in the channel dimensions (particularly channel height, which is set through the force compressing the sample holder o-ring). In spite of the discrepancy in absolute values, these measurements support that the semi-open cell maintains high local gas pressures, and these are at least five orders of magnitude higher than the far field pressure, under the operating conditions we investigated.

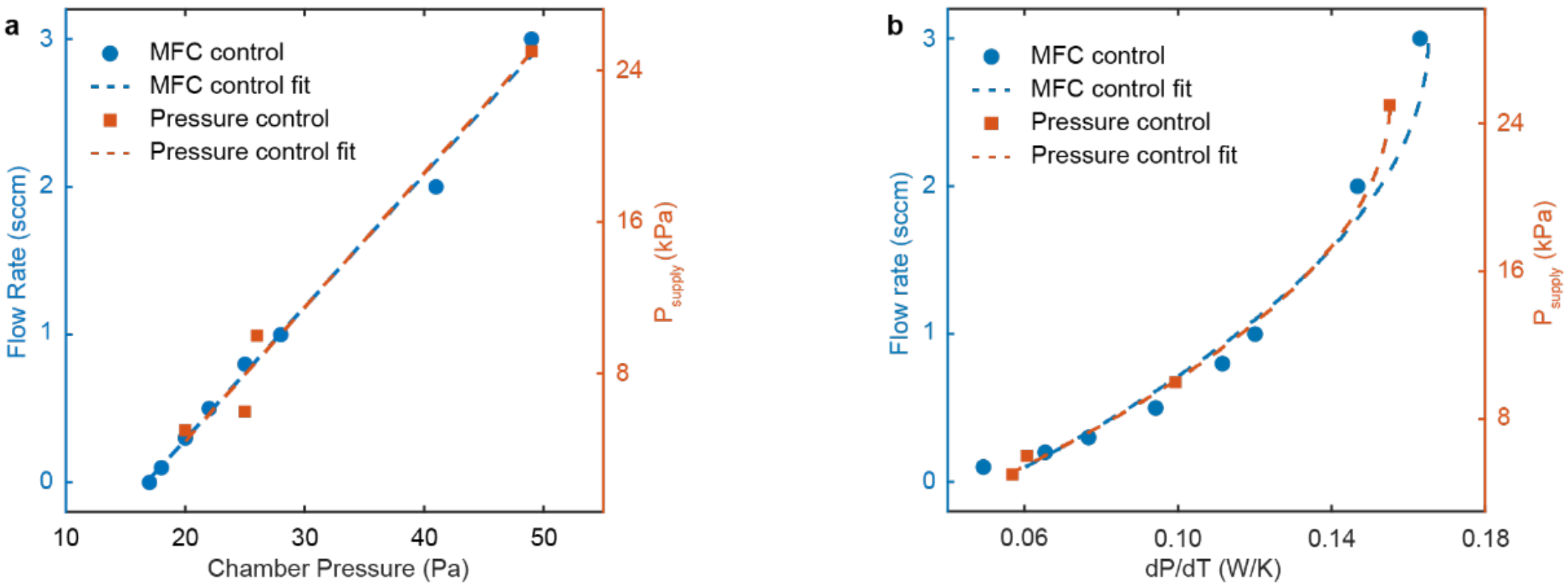

**Fig. 3 Experimental validation of sample-surface gas pressure in the semi-open gas cell in the microscope twin.** (a) MFC flow rate (blue, left axis) and pressure supplied by a pressure controller (orange, right axis) as a function of the microscope twin pressure. Symbols represent experimental measurements and lines represent independent linear fits. (b) The same quantities plotted against the MEMS heater responses, dP/dT. Symbols represent experimental measurements, and curves represent independent quadratic fits constrained to increase monotonically over the measured ranges. In both panels, the two y-axis scales are adjusted to approximately align the fitted lines or curves for visual comparison.

## Applications of semi-open gas cell in iron redox reactions

Our pressure analysis above demonstrates that for the semi-open gas cell geometry used in this study (90× 90 μm and ~25 μm channel height), sample surface gas pressures can be achieved up to about five orders of magnitude higher than the far-field TEM column pressure while still offering good imaging conditions and a pathway available to collect secondary electrons. We therefore expect the ability to monitor, with high spatial and temporal resolution, surface morphological evolution during gas-solid reactions under conditions much closer to practical environments than those achievable in conventional open-cell ETEM experiments (< 10 Pa). We now demonstrate the advantages of this approach for two representative iron redox reactions, hematite reduction in hydrogen and magnetite oxidation in oxygen, comparing their behaviors under conventional ETEM open-cell conditions and the high-pressure, high-flow environments within the semi-open gas cell. These reactions provide an ideal model system because their kinetics and associated surface morphology are pressure-dependent while the transformation pathways are well-established.

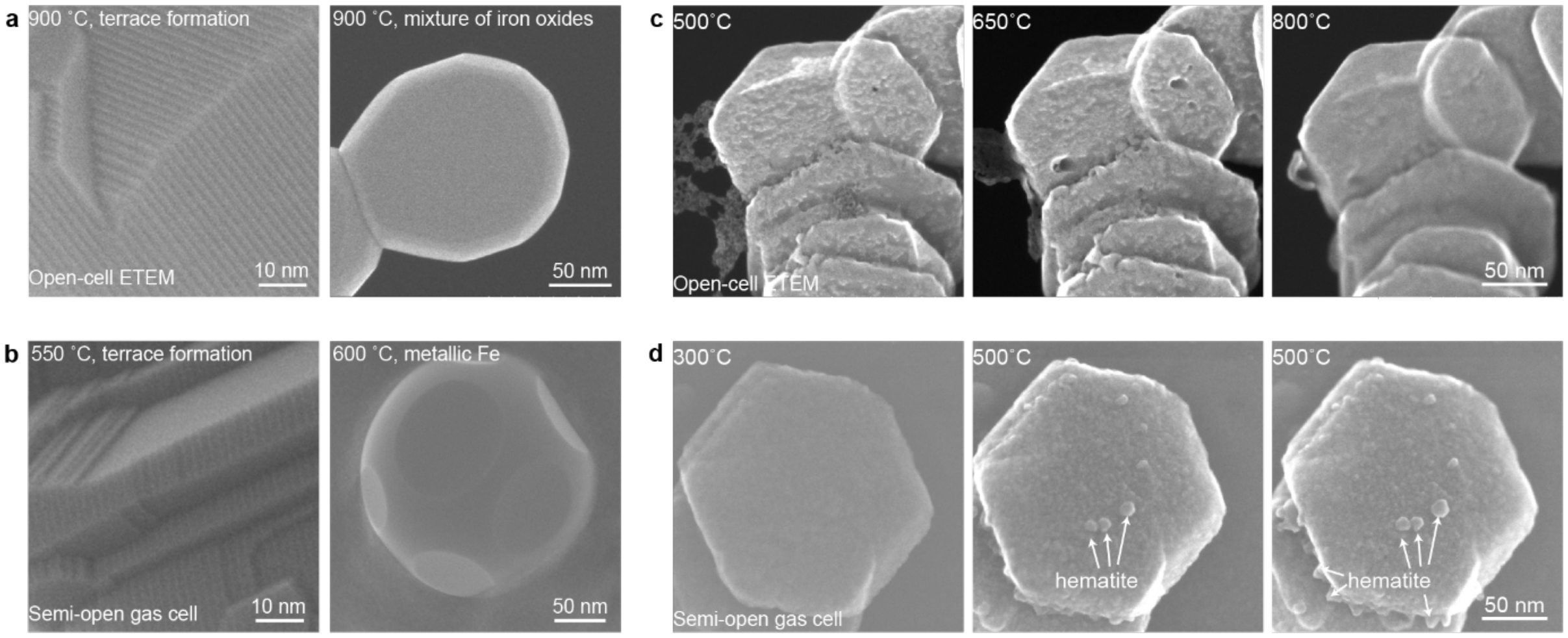

**Fig. 4 Comparison of iron redox reactions monitored by SE imaging in conventional ETEM open-cell and semi-open gas cell design.** (a-b) Hematite reduction in forming gas. (a) Surface morphological evolution at 900 °C in the open cell. (b) Surface terrace formation at 550 °C and subsequent metallic Fe formation at 600 °C in the semi-open cell. (c-d) Magnetite oxidation in pure $O_2$. (c) Removal of surface ligands during oxidation in the open cell. (d) Surface ligand removal and hematite formation in the semi-open cell.

## Hematite reduction in $H_2$

Hexagonal hematite nanoplates (~200 × 200 × 30 nm, Methods) were used as the model system to investigate reduction in hydrogen. The reduction of iron oxides has been extensively studied under conventional ETEM open cell conditions and under ambient-pressure closed gas-cell conditions.(41-44) Here, we extend these studies by using high-pressure SE imaging to directly monitor the surface morphological evolution during hematite reduction; we compare the reaction behavior with that observed in conventional open-cell ETEM under identical gas flow rates.

Under ETEM open-cell conditions, on reducing hematite nanoplates in forming gas (5% $H_2$ in $N_2$), surface step terraces appeared only at temperatures approaching 900 °C (Figure 4a). Local FFT analysis of high-resolution STEM images indicates that wüstite $Fe_{1-x}O$ formed near the hematite plate surface, while hematite persisted in the interior (Figure S10). Similar terrace growth has been reported previously during magnetite reduction in pure $H_2$ at elevated temperatures, associated with surface reconstruction and $Fe_3O_4$-$Fe_{1-x}O$ transformation.(40) Our open-cell observations are therefore consistent with the established gas-phase reduction sequence of iron oxides at elevated temperatures, in which $Fe_{1-x}O$ forms as an intermediate prior to transformation to metallic Fe.(40, 41, 45) In contrast, under semi-open gas cell conditions at the same MFC flow rate (1 sccm), surface terrace formation occurred at ~550 °C (Figure 4b). The ~350 °C reduction in the onset temperature of reduction-induced surface reconstruction indicates a significant acceleration of reduction kinetics under the elevated gas pressures enabled by the semi-open cell design.

Importantly, the semi-open cell experiments showed surface roughening and localized restructuring of the newly formed metallic iron at ~600 °C. Such morphological features were not observed in the open-cell ETEM experiments even at temperatures up to 900 °C. These results highlight the strong influence of gas pressure on iron oxide reduction kinetics,(45) and demonstrate direct visualization of a process that is not seen under low pressure open-cell ETEM conditions.

### Magnetite oxidation in $O_2$

We next compared the oxidation behavior of magnetite nanoplates of similar morphology (Methods) under the different oxygen pressure conditions available in the open-cell and semi-open gas cells. Magnetite oxidation typically proceeds through maghemite and eventually transforms into hematite.(46, 47) It is well known that this oxidation process can be strongly hindered by surface-bound organic ligands, which block access of oxygen molecules to the magnetite surface and therefore slow the transformation.(48) In our experiments, the as-prepared magnetite nanoplates were covered by a thin layer of oleate ligands (1-2 nm) originating from the synthesis procedure.(49) Under open-cell ETEM conditions, residual surface contamination remains during oxidation even at temperatures up to ~650 °C (Figure 4c). In contrast, in the semi-open gas cell under the same oxygen flow rate, the higher-pressure environment enabled more effective removal of the surface organic layer (Figure 4d). As a result, the magnetite surface appeared clean at 300 °C. At ~500 °C, nanoparticle formed and continued to grow over time. Local FFT analysis provide evidence for maghemite formation, with tentative indication of hematite (Figure S11). These observations demonstrate that the reaction environment enabled by the semi-open cell configuration facilitates cleaner reaction surfaces and accelerates the oxidation process.

These two iron redox reactions highlight distinct advantages of the semi-open cell for studying gas-solid reactions, in both cleaning the sample and driving reactions. Compared with conventional low-pressure open-cell ETEM experiments, the higher-pressure environment enabled by the semi-open cell design allows SE imaging to directly visualize surface reconstruction and phase transformations that may be inaccessible under conventional ETEM conditions.

## Increasing sample-surface pressure by tuning the semi-open cell geometry

The pressure analysis and application examples above have used a semi-open gas cell geometry with a 90 μm × 90 μm orifice and a channel height of ~25 μm. For this geometry, we showed that the sample-surface pressure can be readily adjusted by varying the MFC flow rate, due to its linear dependence on flow rate (Figure 2a). To explore the possibility of further increasing the sample-surface pressure in the semi-open cell, we used COMSOL Multiphysics to understand how the local pressure can be tuned through geometric parameters of the cell, particularly the orifice size and channel height. Because both parameters strongly influence gas transport and the pressure distribution across the semi-open cell geometry, we evaluate both the sample-surface pressure, and the associated inlet pressure drop as functions of these geometric variables.

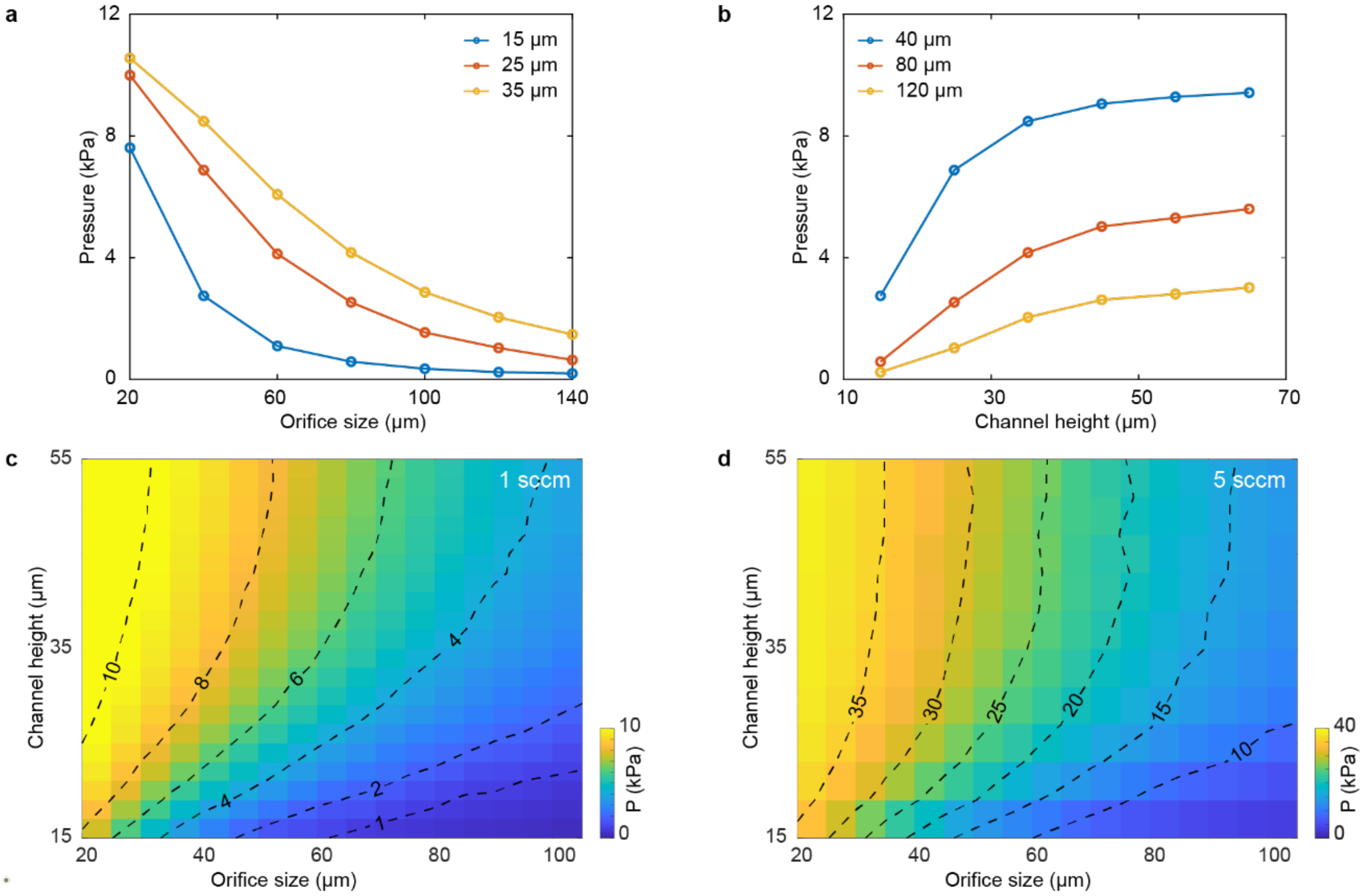

**Fig. 5 Tuning sample-surface pressure through semi-open cell geometry.** (a) Simulated sample-surface pressure as a function of orifice size for three channel height. (b) Simulated sample-surface pressure as a function of channel height for three orifice sizes. Simulations in (a) and (b) were performed at a gas flow rate of 1 sccm. The corresponding inlet pressure drops for different orifice sizes and channel heights are shown in Figure S12. (c-d) Two-dimensional substrate pressure maps for different orifice sizes and channel heights at flow rates of (c) 1 sccm and (d) 5 sccm.

Figure 5a-b show the simulated gas pressure at the substrate at various cell geometries and constant mass flow rate (1 sccm). The simulations show that reducing the orifice size increases the substrate pressure (Figure 5a), with relatively little effect on the inlet pressure drop (Figure S12). Similarly, increasing the channel height enhances the substrate pressure (Figure 5b) but also results in a larger inlet pressure drop. These results demonstrate that both reducing the orifice size and increasing the channel height can effectively enhance the substrate pressure. These trends also indicate the interplay between orifice conductance and channel flow resistance in the semi-open cell geometry. At small orifice sizes, gas transport from the semi-open cell into the TEM is primarily restricted by the orifice, leading to pressure build-up upstream of the opening. As the orifice size increases, its conductance increases, reducing its dominance in the overall flow resistance. Consequently, channel height and orifice size should be considered together.

To guide future experimental design, we present two-dimensional maps of the simulated substrate pressure as a function of orifice size and channel height at gas flow rates of 1 and 5 sccm, respectively (Figure 5c-d). Building on trends observed in Figure 5a-b, these maps show the combined effects of both geometric parameters and provide a practical guide for selecting suitable cell geometries and gas flow rates to achieve a target substrate pressure. In practice, the channel height and gas flow rate are readily adjusted by tuning the compression of the O-ring between the chips and the MFC settings. In contrast, the orifice size is fixed during top chip fabrication and cannot be easily changed during experiments. Although reducing orifice size increases the achievable pressure, it also introduces practical trade-offs, including a reduced field of view and increased experimental difficulty in aligning the top chip opening with the heater region on the bottom chip. Consequently, the orifice geometry must be selected by balancing the desired reaction pressure against experimental constraints such as sample size, heater geometry on the bottom chip and imaging requirements.

# Conclusion

The semi-open gas cell design we have described enables SE imaging of gas-solid reactions at sample-surface pressures up to five orders of magnitude higher than the far-field TEM column pressure, representing approximately three orders of magnitude increase over conventional ETEM open-cell configuration. Using iron redox reactions as model system, we demonstrate that the semi-open cell design reveals reaction kinetics and surface evolution that are not accessible under low-pressure ETEM conditions. By combining experimental pressure measurements with the COMSOL simulations, we determined the pressure and flow distribution within the semi-open cell and demonstrated how the geometry of the gas transport pathway dictates the reaction environment in the cell. This capability is compatible with conventional environmental microscopes, yet unlocks new opportunities to directly monitor surface morphological evolution during gas-solid reaction using SE imaging under pressure regimes that have not previously been accessible in ETEM experiments. Importantly, the achievable pressure is no longer limited by the configuration of an ETEM but can be engineered through orifice size and channel height, providing a new platform for tailoring local reaction environment in future gas-phase TEM studies.

# Methods

## Materials

Hematite and magnetite nanoplates were synthesized following previously reported protocols.(49, 50) For the hematite synthesis, 0.273g $FeCl_3 \cdot 6H_2O$ (Fluka) was mixed with 10 mL ethanol and 600 μL deionized water. The mixture was sealed in a Teflon-lined autoclave and heated at 180 °C for 18 h. After the reaction, the hematite nanoplates were collected by centrifugation, washed with deionized water and ethanol, and then dispersed in 20 ml of trioctylamine (Sigma-Aldrich) containing 1 g of oleic acid (Alfa Aesar/Thermo Fisher Scientific) prior to use. For the preparation of magnetite, the hematite dispersion was transferred to a three-neck flask and heated to 370 °C under flowing $H_2$ (5%) and $N_2$ (95%) atmosphere for 30 min, resulting in the conversion of hematite to magnetite.

## Open cell Environmental TEM

Conventional open-cell Environmental TEM (ETEM) experiments were performed on a probe-corrected Hitachi HF5000-IS microscope operated at 200 kV, equipped with a cold field-emission gun and an Everhart-Thornley secondary-electron (SE) detector. For iron redox experiments, synthesized iron oxide nanoplates were deposited onto a MEMS heater chip (HTN 0101H, Norcada Inc., Canada). The chip was mounted on a single-tilt heating holder (Hitachi High-Tech Inc., Canada) before inserting into the microscope. Oxygen and forming gas (5% $H_2$ in $N_2$) were used for pressure measurements and iron redox reactions. The mass flow rate was controlled using a mass flow controller and varied between 0 and 6 sccm. The far-field pressure in the ETEM column was monitored by a full-range vacuum gauge mounted in the microscope column.

## Semi-open gas cell TEM

Semi-open gas cell experiments were conducted using a closed gas cell holder (MHS-5000GR, Hitachi High-Tech Inc., Canada). The semi-open cell consisted of a MEMS heating bottom chip (HTN-0203-25, Norcada Inc., Canada), a customized top chip containing a square back-etched orifice (90 × 90 μm) (Norcada Inc., Canada), and several O-rings used for sealing. The gas cell was assembled by aligning the orifice on the top chip with the window region of the bottom chip prior to insertion into the ETEM. The channel height of the cell is primarily set by the compression of the O-ring between the top and bottom chips during assembly. Importantly, because the entire gas cell holder and gas delivery lines are evacuated by the turbomolecular pump (TMP) of the ETEM column, both the air-lock pumping time and the waiting period before opening the column valve are significantly longer than that required for conventional open-cell ETEM experiments. Gas was supplied through the TEM holder tubing either at controlled flow rates (1-5 sccm) using a MFC integrated with the ETEM system, or at controlled pressure using an external gas handling system (GHS, Hitachi High-Tech Inc., Canada). The GHS maintained a constant inlet-pressure by automatically regulating gas supply and evacuation using feedback from integrated pressure sensors.

For sample-surface pressure measurement, no samples were loaded on the bottom heating chip. The thermal response of MEMS heater under different gas supply conditions and gas atmospheres was recorded using Blaze software (Hitachi High-Tech Inc., Canada) in both the ETEM column and an external ETEM vacuum test chamber. For iron redox experiments, as-prepared iron oxide nanoplates were deposited on the window region of the bottom heating chip. The MEMS heating chips were calibrated at the desired flow rate or elevated pressure using Blaze software prior to the experiments. ADF-STEM and corresponding SE images were acquired with a probe current of 425 pA, a semi-convergence angle of 23 mrad, a collection angle of 40-213 mrad, and frame time of 8.3 s. The dose per frame was calculated to be $4.4 \times 10^3$-$1.1 \times 10^5$ $e^-/\text{Å}^2$.

## COMSOL simulations

Fluid dynamics simulations were conducted using COMSOL Multiphysics. The gas was modeled as an adiabatic, compressible ideal gas. The High Mach Number Flow, Laminar Module Module was used to solve the pressure distribution and gas velocity within the semi-open cell and surrounding chamber. The simulation geometry included the inlet channel, the MEMS chip region, the orifice, and the surrounding vacuum environment. The inlet gas pressure, inlet volumetric flow rate, and far-field chamber pressure were used as boundary conditions, and these parameters were experimentally measured during operation of the semi-open gas cell in the test vacuum chamber. Because the pressure sensor is located upstream in the gas handling system, a pressure drop ($\Delta P$) exits between the measured inlet pressure and the entrance of the gas cell. The pressure loss along the gas delivery line connecting the gas handling system to chip was estimated using the Hagen-Poiseuille equation [1]:

$$\Delta P = \frac{8\mu Q}{\pi} \sum \frac{L_i}{R_i^4} \tag{1}$$

where $\mu$ is the dynamic viscosity, $Q$ is the volumetric flow rate, $L_i$ is the length of the gas inlet line and $R_i$ is the corresponding inner radius.

The inlet boundary conditions were defined by the inlet flow rate and pressure, with the pressure corrected using the Hagen-Poiseuille equation to account for pressure loss along the gas delivery line. The outlet boundary conditions were defined by the far-field pressure and the characteristics of the vacuum pumping system. A no-slip boundary condition was applied to all remaining fluid-solid boundaries. The mass and momentum balance equations were solved for various inlet flow rates. A stationary solver was used with a relative tolerance of 0.005. The steady-state mass and momentum balance equations are given by:

$$\nabla \cdot (\rho \boldsymbol{u}) = 0 \tag{2}$$

$$\rho(\boldsymbol{u} \cdot \nabla)\boldsymbol{u} = \nabla \cdot [-P\boldsymbol{I} + \boldsymbol{K}] + \boldsymbol{F} \tag{3}$$

where $P(\boldsymbol{x})$ and $\boldsymbol{u}(\boldsymbol{x})$ represent the pressure and velocity fields obtained from the simulation, $\rho$ is the gas density, $\boldsymbol{I}$ is the identity tensor, $\boldsymbol{K}$ is the viscous stress tensor, and $\boldsymbol{F}$ represents external body forces.

The number density $n_V$ was calculated using the ideal gas law:

$$n_V(x, y, z) = \frac{P(x, y, z)}{k_B T(x, y, z)} \tag{4}$$

The area number density $n_A$ at the orifice was determined by integrating the number density along vertical paths in z direction:

$$n_A(x, y) = \int_0^{\infty} n_V(x, y, z) dz \tag{5}$$

The average outlet velocity $U^*$ was defined as the mean velocity of gas exiting the gas cell through the orifice opening:

$$U^* = \frac{1}{A} \iint |\boldsymbol{u}| dxdy \tag{6}$$

where $A$ is the outlet area and $\boldsymbol{u}$ is the velocity field at the outlet at the chip surface.

The average temperature in the outlet was determined using the following:

$$T^* = \frac{1}{AH} \iiint T(x, y, z) dxdydz \tag{7}$$

Pressure, number density, and area number density were nondimensionalized using the following characteristic parameters:

$$P^* = \frac{1}{2} \rho (U^*)^2 \tag{8}$$

where $\rho$ is the inlet gas density at the substrate.

$$n_V^* = \frac{P^*}{k_B T^*} \tag{9}$$

$$n_A^* = n_V^* H \tag{10}$$

where $H$ being the thickness of the chip, 0.3 mm.

## Supporting Information

Supporting Information is available online.

## Acknowledgements

PM and PJ acknowledge funding from MIT Lincoln Laboratory, supported by the Under Secretary of Defense for Research and Engineering under Air Force Contract No. FA8702-15-D-0001. AŻ acknowledges the Polish-American Fulbright Commission and Institute of International Education. This work was carried out using MIT.nano Characterization Facilities. This material is based upon work supported by the Under Secretary of War for Research and Engineering under Air Force Contract No. FA8702-15-D-0001 or FA8702-25-D-B002. Any opinions, findings, conclusions or recommendations expressed in this material are those of the author(s) and do not necessarily reflect the views of the Under Secretary of War for Research and Engineering. © 2026 Massachusetts Institute of Technology. Delivered to the U.S. Government with Unlimited Rights, as defined in DFARS Part 252.227-7013 or 7014 (Feb 2014). Notwithstanding any copyright notice, U.S. Government rights in this work are defined by DFARS 252.227-7013 or DFARS 252.227-7014 as detailed above. Use of this work other than as specifically authorized by the U.S. Government may violate any copyrights that exist in this work.

## Conflict of Interest

The other authors declare no conflict of interest.

**Supporting Information**

# Secondary electron imaging of materials reactions at elevated pressure by transmission electron microscopy using a semi-open gas cell

Hanglong Wu,[1]* Prabhat K. Jandhyala,[2] Paul A. Miller,[1] Andrzej Żak,[1,3] Yeji Kim,[1] Polina Anikeeva,[1] Stas Dogel,[4] and Frances M. Ross[1]*

[1] *Department of Materials Science and Engineering, Massachusetts Institute of Technology, Cambridge, Massachusetts 02139, United States*

[2] *Advanced Materials and Microsystems Group, MIT Lincoln Laboratory, 244 Wood Street, Lexington, Massachusetts 02421, United States*

[3] *Wroclaw University of Science and Technology, Faculty of Chemistry, Institute of Advanced Materials Wybrzeże Wyspiańskiego 27, Wroclaw 50-370, Poland*

[4] *Hitachi High-Tech Canada, Inc., 89 Galaxy Blvd. Suite 14, Toronto, Ontario M9W 6A4, Canada*

*Hanglong Wu
Email: hanglong@mit.edu
*Frances M. Ross
Email: fmross@mit.edu

**This PDF file includes:**

Supporting text
Figures S1 to S12
Acknowledgements

# Supporting Information Text

## Estimating the boundary conditions for COMSOL simulation of gas pressure

Boundary conditions for the simulation were obtained in different ways. We calculated the pressure loss through the tubing and connectors using the Hagen-Poiseuille equation and found that the pressure drop along the gas delivery line should be less than 10% compared to the applied inlet pressure. This indicates that the local pressure at the entrance to the cell can be approximated by the applied inlet pressure. Other boundary conditions were obtained through experimental measurements made using a customized test vacuum chamber that has a small and relatively simple geometry (Figure S5). Experiments consisted of flowing gas into the holder and semi-open cell using the same MFC that controls the microscope gas flow and measuring pressure at a well-defined gauge location while pumping with a pump of known pumping speed. We incorporated the complete geometry, including the chamber dimensions, pump and gauge locations, and TEM holder and semi-open cell, in a three-dimensional (3D) fluid mechanics simulation. With well-defined gas flow pathway and gas delivery conditions, this simulation approach enables modeling of gas transport behaviors in the semi-open geometry, such as 3D distribution of particle density and velocity, while maintaining experimentally validated boundary conditions.

## Validating the sample-surface pressures using MEMS heater responses

We first show measurements of heater response under static pressure conditions (Figure S9). In this setup, the test chamber was filled with gas through a semi-open cell in the gas cell holder set to a chosen pressure (Figure S9a). The MEMS heater power required to achieve a given temperature was recorded over a wide pressure range, from ~40 Pa to ambient pressure. Figure S9b shows that the heater power increases linearly with temperature at a fixed pressure. At higher pressure, the increased heat transfer between the heater and surrounding gas molecules results in greater heat dissipation, which requires higher input power to maintain the same temperature. This behavior can be quantified using dP/dT, defined as the rate of heater input power with temperature at a given pressure. As shown in Figure S9c, dP/dT increases with pressure before reaching a plateau for $P \geqq 7000$ Pa, indicating that gas-mediated heat transfer enters a saturation regime, where further increases in gas pressure no longer enhance heat dissipation from the heater. In contrast, below 7000 Pa, the heater response remains strongly pressure dependent, offering a straightforward way to estimate local gas pressure under static equilibrium conditions.

Continuous flow conditions are expected to change the relationship between power and temperature (Figure S9d-f). In this configuration, gas was delivered through the same holder either under pressure-control mode or mass-flow-control mode and continuously pumped away by a vacuum pump connected to the test chamber (Figure S9d). This setup reproduces the dynamic gas-flow environment and choked-flow conditions expected in the semi-open cell. The heater power required to maintain a given temperature was measured at different gas flow rates (Figure S9e), and the corresponding dependence of dP/dT on pressure is summarized in Figure S9e. In contrast to the static-pressure case, where dP/dT reaches a plateau, the dependence of dP/dT on mass flow rate approximately follows a sub-linear power-law scaling with an exponent of ~0.35. This behavior likely reflects additional flow-induced heat transfer (e.g. enhanced convection), leading to greater heat dissipation from the heater than observed under static equilibrium conditions.

# Figures

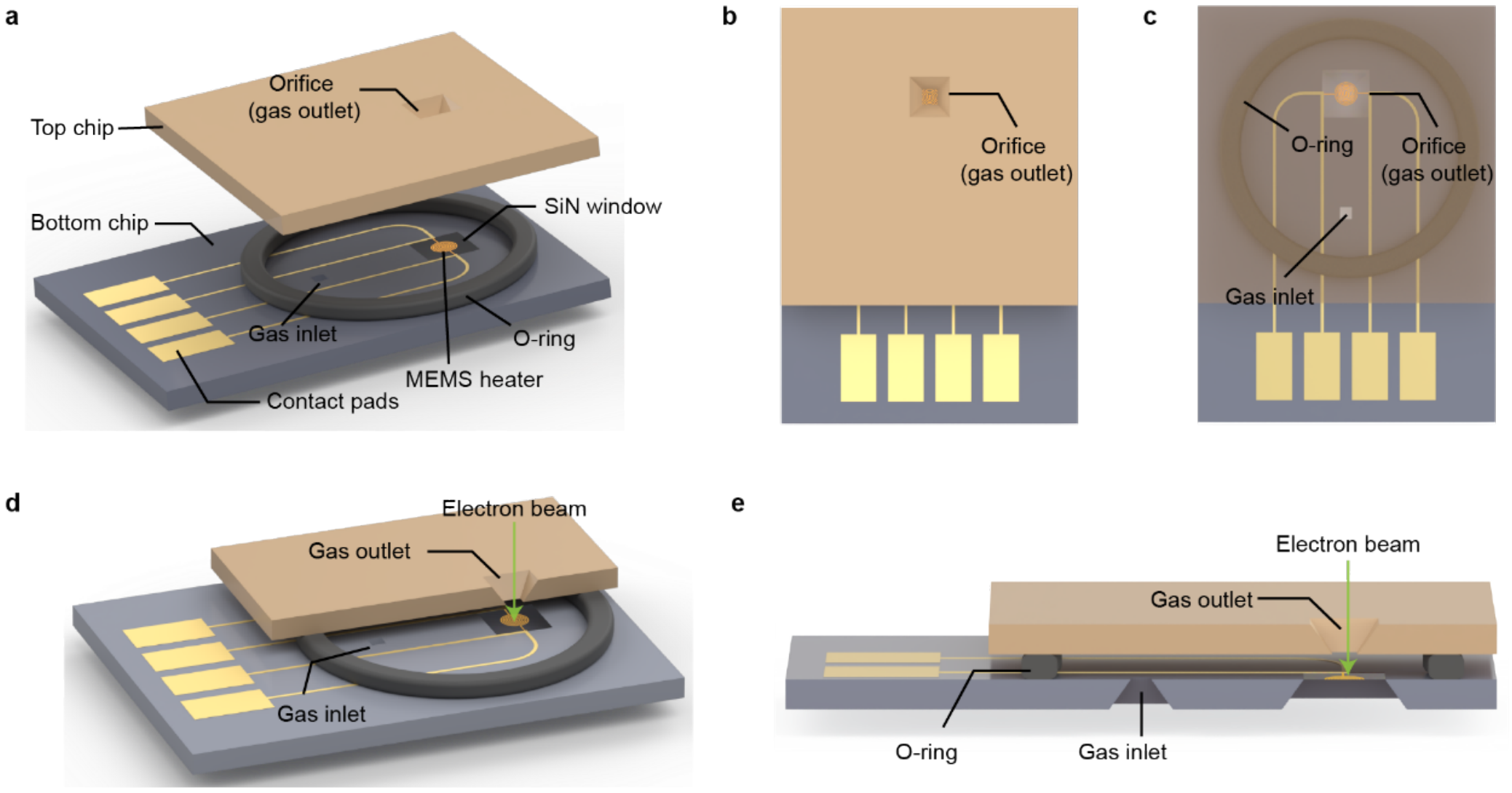

**Fig. S1.** Rendered views of the proposed semi-open gas cell for high-pressure SE imaging in E-STEM. (a) Exploded view showing the contact pads, MEMS heater, O-ring and $Si_xN_y$ viewing window on the bottom chip and orifice on the top chip. (b-c) Top view of the assembled semi-open cell, with the chip rendered transparent in (c) to reveal the gas inlet, O-ring and $Si_xN_y$ viewing window. (d-e) Oblique view with half of the top chip omitted to reveal the cell interior. (e) Side view of the assembled semi-open cell. The green arrow in (d-e) shows the electron beam path through the top-chip orifice and bottom-chip $Si_xN_y$ viewing window.

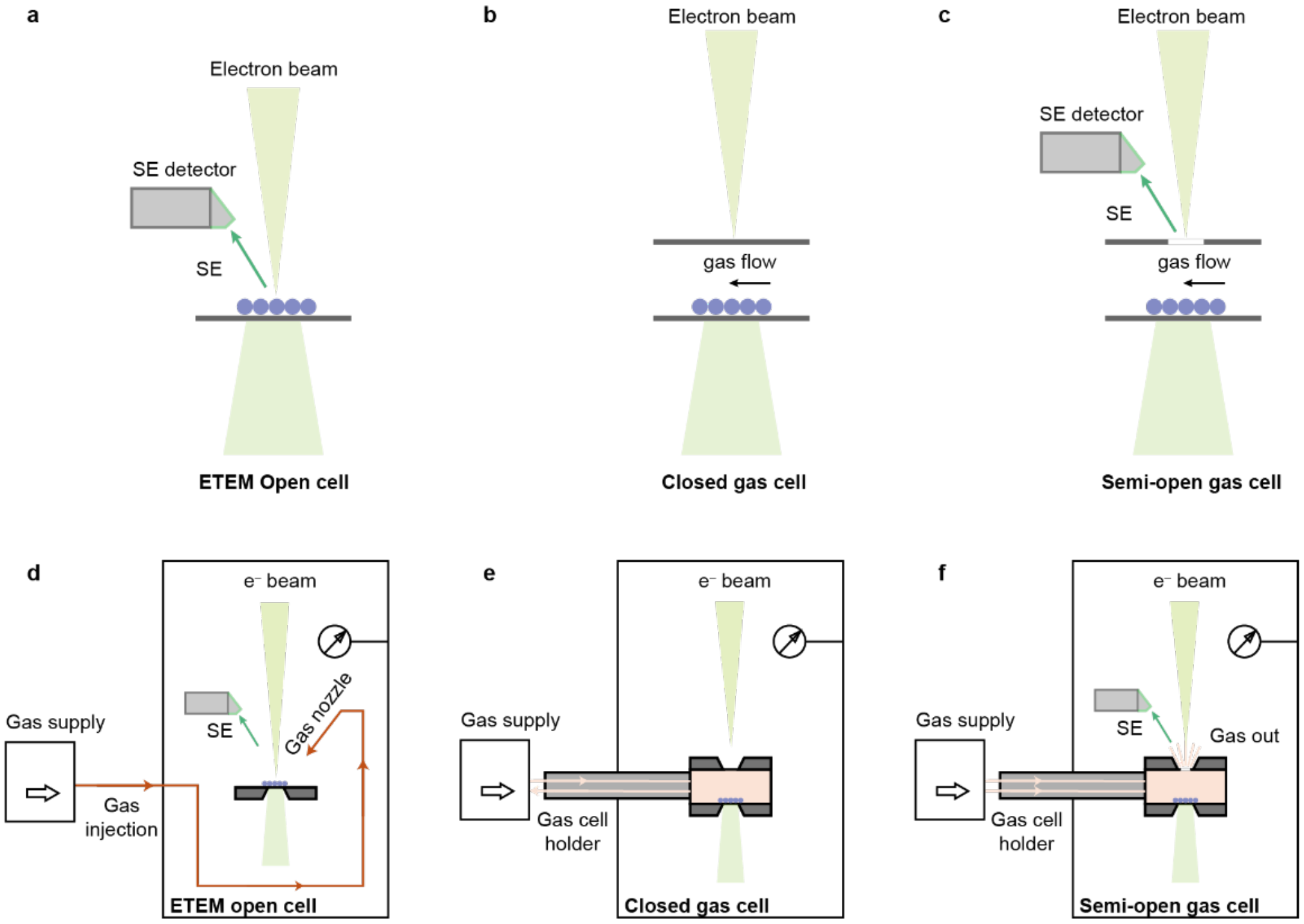

**Fig. S2.** Schematics of three gas-phase TEM setups for imaging solid-gas reactions. (a,d) Conventional ETEM open cell. (b,e) Closed gas cell. (c,f) Semi-open gas cell. In the ETEM open-cell, gas is delivered to the sample surface through a gas injection nozzle. In the closed gas cell, gas enters through the gas cell holder’s inlet line and exits through its exhaust line. In the semi-open gas cell, both holder lines supply gas, which exits through the top-chip orifice and is evacuated by the differential pumping systems in the microscope column. In the closed gas cell, the top-chip $Si_xN_y$ membrane blocks the secondary electron signals emitted from the sample from reaching the SE detector.

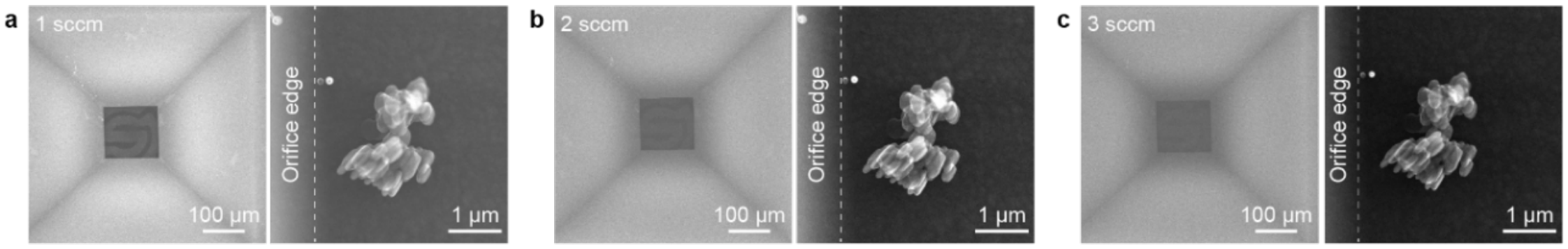

**Fig. S3.** Shadowing at the orifice edge under flow-controlled conditions at MFC flow rates of (a) 1 sccm, (b) 2sccm and (c) 3 sccm. In each panel, the left image is a low-mag SE image showing the top-chip orifice and the right image is an SE image of magnetite nanoplates near the orifice edge. Shadowing appears minimal at all three flow rates, as under pressure-controlled conditions.

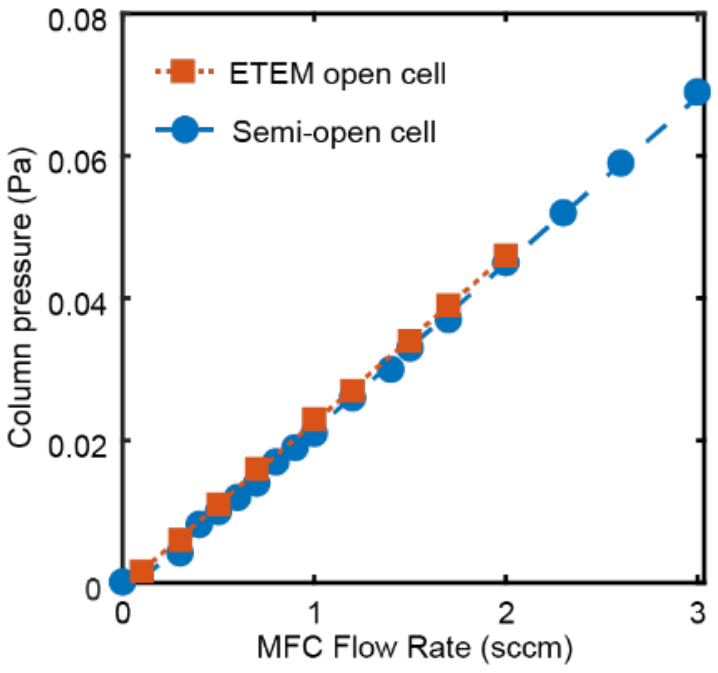

**Fig. S4.** Column pressure in ETEM as a function of the MFC flow rate during open cell (orange) and semi-open cell (blue) experiments.

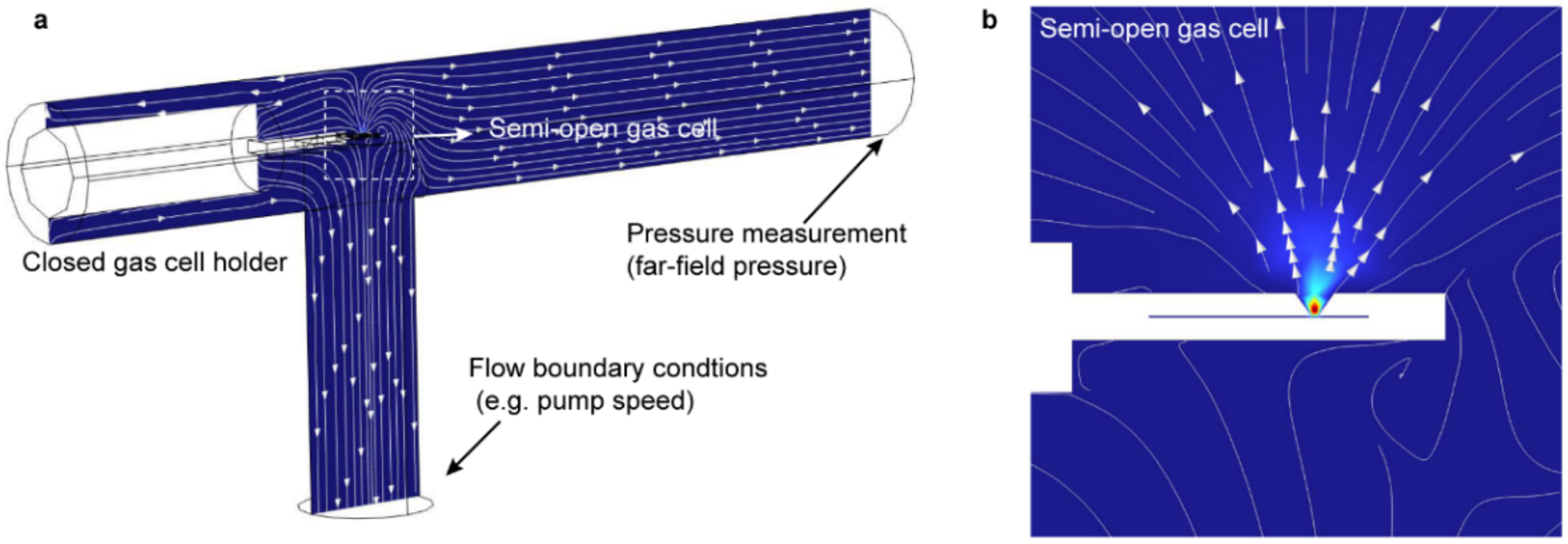

**Fig. S5.** ETEM vacuum test chamber (microscope twin) and simulated gas flow. (a) Test chamber under gas flow conditions. A closed gas cell holder supports the semi-open cell at its tip. Gas is delivered using the same MFC that controls the microscope gas flow, and the far-field pressure is measured by a Pirani vacuum gauge (Edwards APG200). The chamber is continuously evacuated at a known pumping speed by a dry scroll roughing pump (Edwards mXDS3) operating at 60 HZ. The COMSOL model incorporates the complete chamber geometry, including the chamber dimensions, pump and gauge locations, and TEM holder and semi-open cell. Arrows indicate the simulated gas flow within the chamber. (b) Simulated gas flow through the semi-open cell in the vacuum chamber. Arrows show the gas plume emerging from the orifice into the surrounding vacuum chamber.

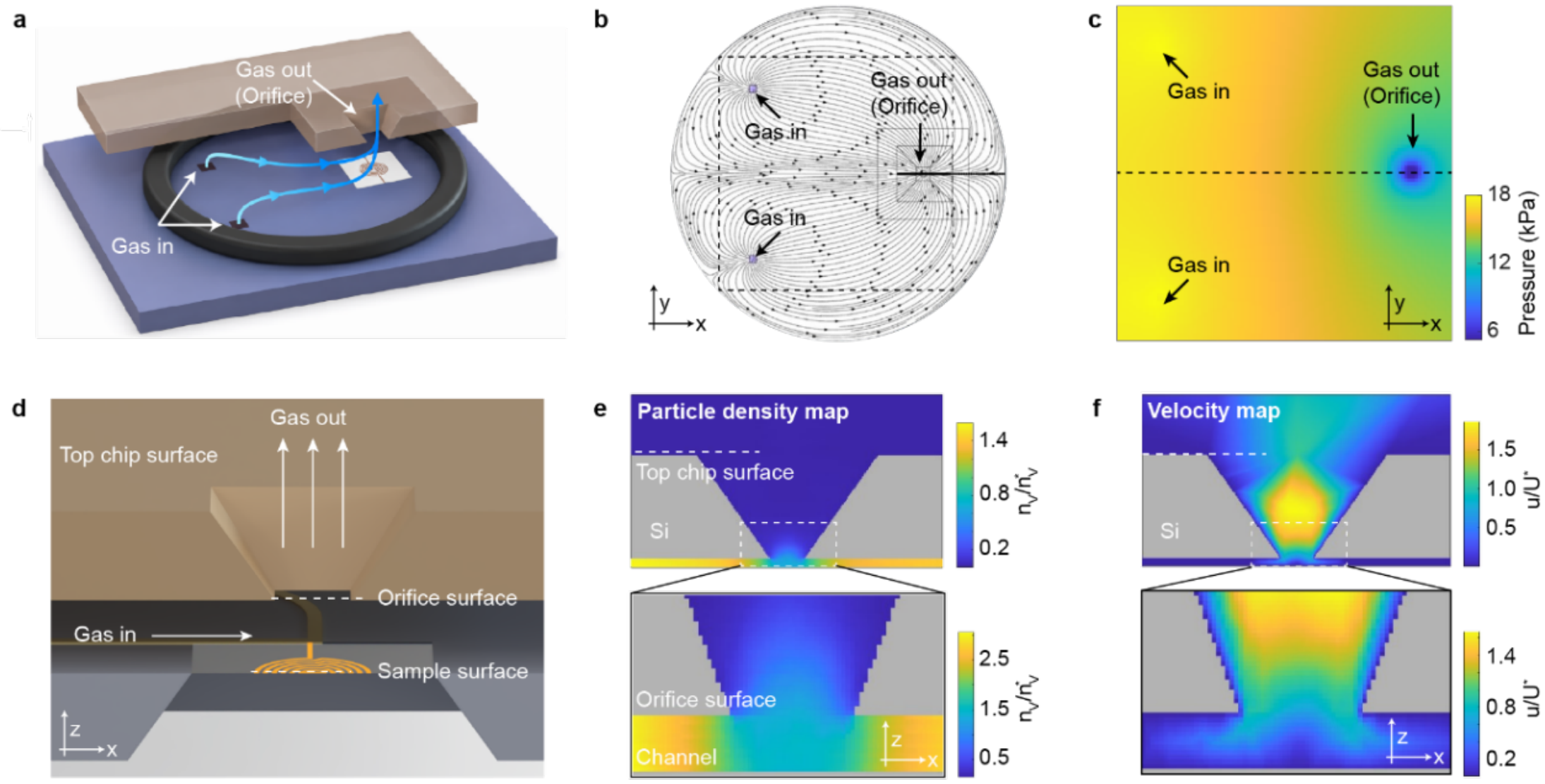

**Fig. S6.** Simulated gas pressure and flow in the semi-open gas cell. (a) Two-inlet gas cell configuration used in the high-pressure SE imaging experiments and simulations. The blue arrows indicate the gas flow path from the two inlets in the bottom chip to the orifice in the top chip. In the main text, the schematic shows one inlet for simplicity. (b-c) Two-dimensional (2D) maps of gas flow (b) and pressure (c), respectively, at the bottom-chip surface. Arrows indicate the two gas inlets and the location of the orifice, through which gas exits into the TEM column. (d) Cross-sectional view of the semi-open gas cell. Arrows indicate the inlet and outlet flow directions, and dashed lines mark the orifice surface and sample surface. (e-f) 2D maps of normalized gas particle density (e) and gas velocity (f), respectively, for $O_2$ gas flow through a 90-μm orifice into the vacuum region of the TEM column at a MFC flow rate of 3 sccm. In each panel, the upper image shows the full cell cross section, and the lower image enlarges the dashed region in the upper image to show the distribution within the 25-μm-thick gas flow channel.

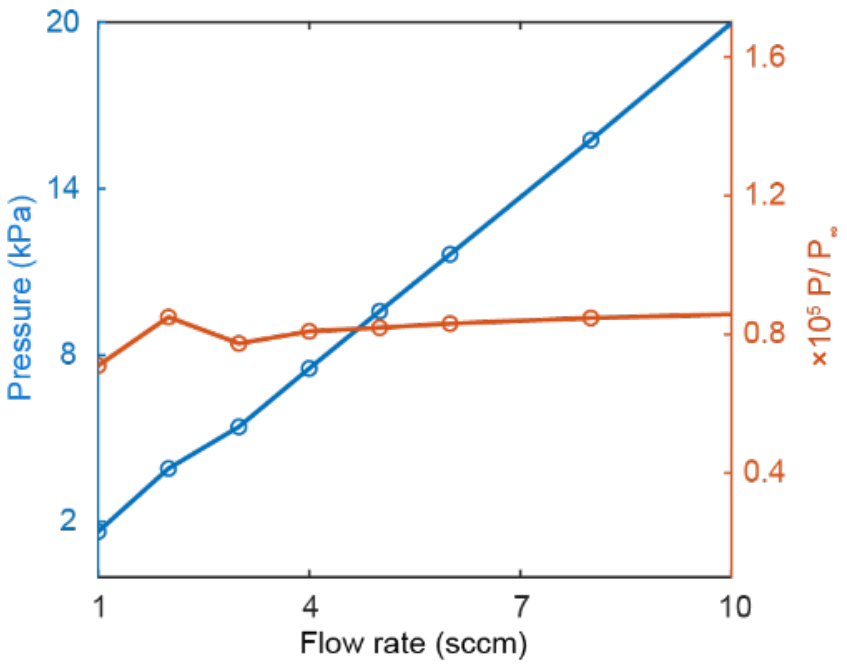

**Fig. S7.** Simulated sample-surface pressure, P, (left axis) and normalized pressure, $P/P_\infty$, (right axis) as a function of MFC flow rates. Deviation of $P/P_\infty$ from the linear trend at flow rates below 2 sccm might reflect variations in the far-field pressure.

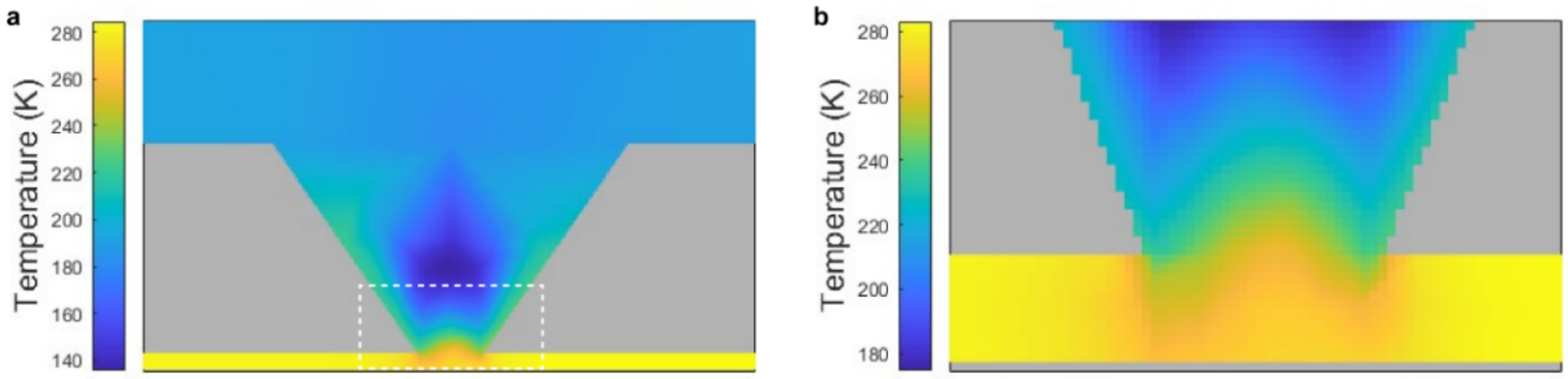

**Fig. S8.** Two-dimensional temperature distribution in the semi-open cell at 3 sccm. (a) Temperature map of the full gas cell cross section. (b) Enlarged view of the temperature distribution within the gas flow channel.

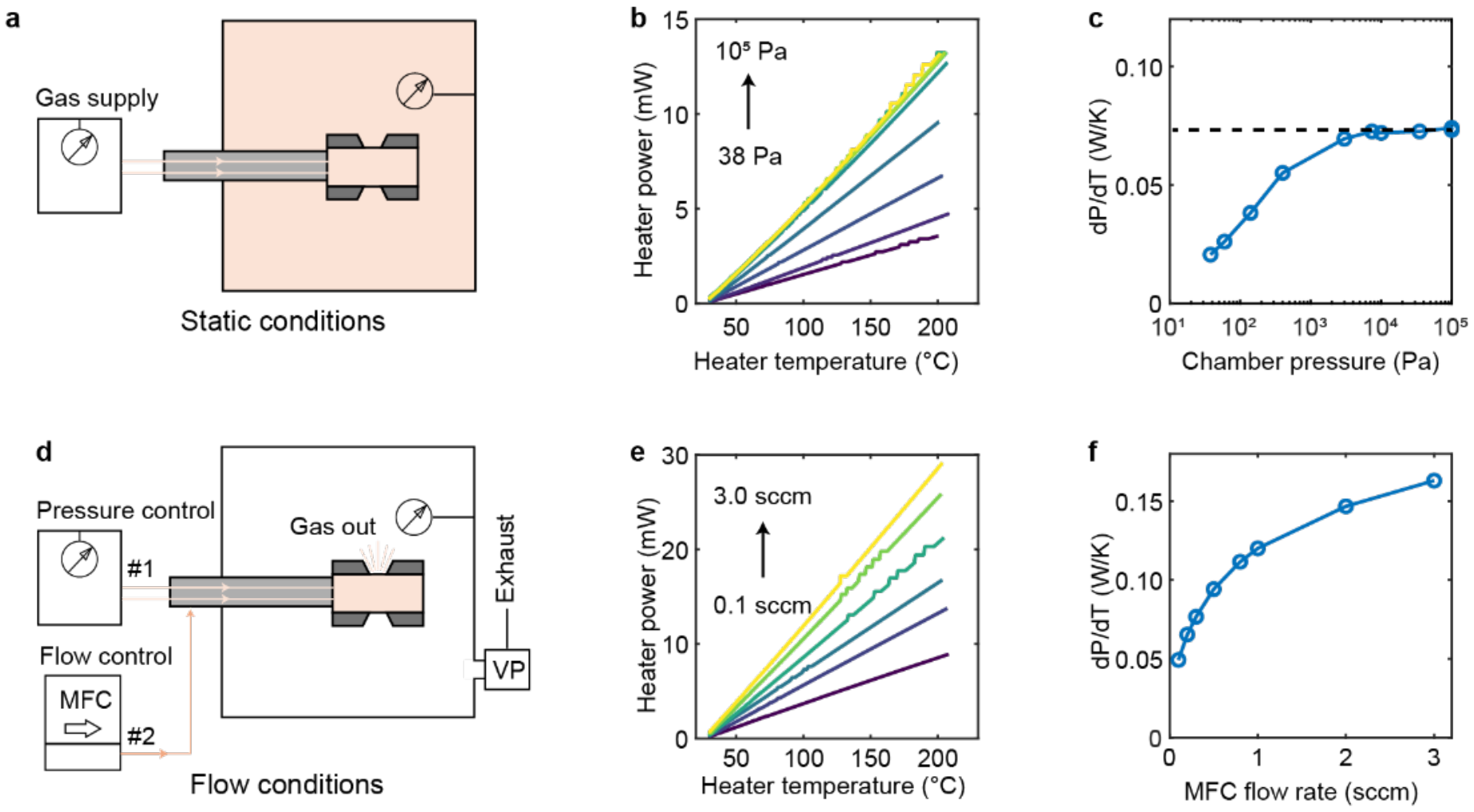

**Fig. S9.** Experimental validation of sample-surface gas pressure in the semi-open gas cell using the MEMS heater response in a microscope twin. (a-c) Static-pressure calibration. (a) Schematic of the gas cell holder inside the microscope twin at controlled chamber pressure. (b) Plots of MEMS heater power as a function of temperature at different chamber pressures. (c) Temperature dependence of heater power (dP/dT), obtained from the slopes of the power-temperature plots in (b), as a function of chamber pressure. The dashed line indicates the plateau value of $dP/dT \approx 0.075$. (d-f) Measurements under continuous gas flow conditions. (d) Schematic of the gas cell holder inside the microscope twin under continuous flow conditions, with gas supplied under either pressure-controlled or flow-rate controlled mode and evacuated by a vacuum pump. (e) MEMS heater power as a function of heater temperature at different MFC flow rates. (f) dP/dT as a function of flow rate.

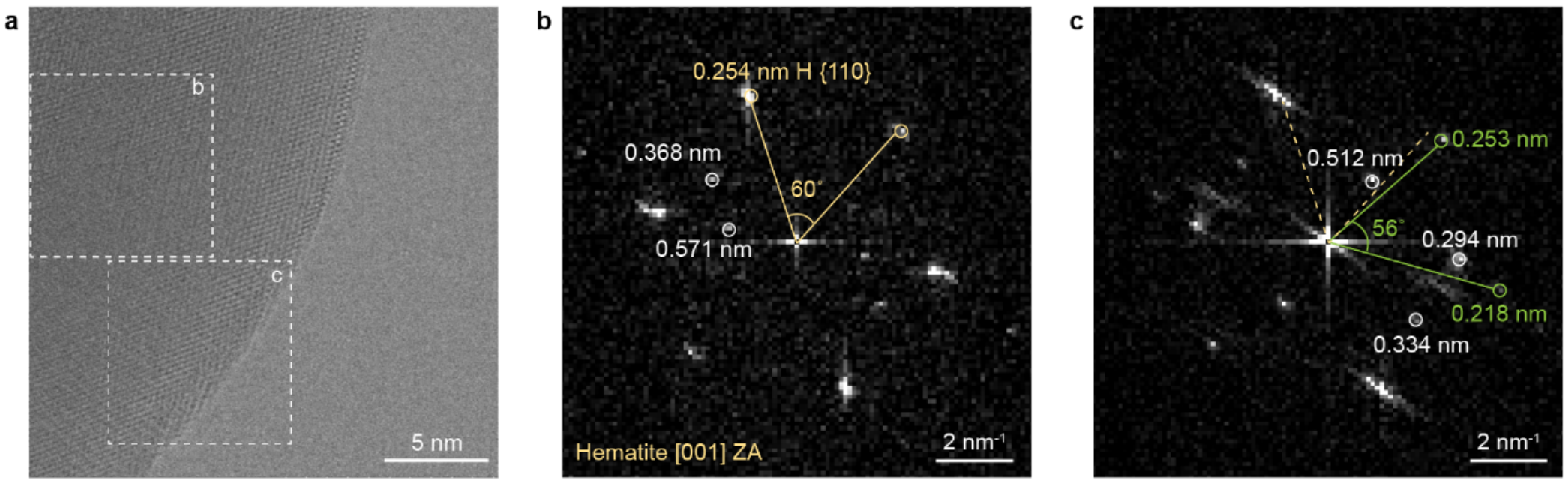

**Fig. S10.** Local FFT analysis of a hematite particle during hydrogen reduction at 900 °C. (a) BF-STEM image showing two regions (b-c) selected for FFT analysis, in the particle interior (b) and particle edge (c), respectively. (b) FFT from particle interior showing reflections near 0.254 nm, consistent with hematite {110}. The marked 60° angle indicates the separation between adjacent {110} reflections along the hematite [001] zone axis (ZA). Additional FFT spots at 0.368 nm and 0.571 nm are indicated. (c) FFT from particle edge showing reflections at 0.253 nm and 0.218 nm (green), separated by 56°. These can be indexed to wüstite FeO {111} and {200}, respectively. Dashed lines indicate the hematite {110} directions shown in (b). Additional spots near 0.512, 0.294 and 0.334 nm are marked.

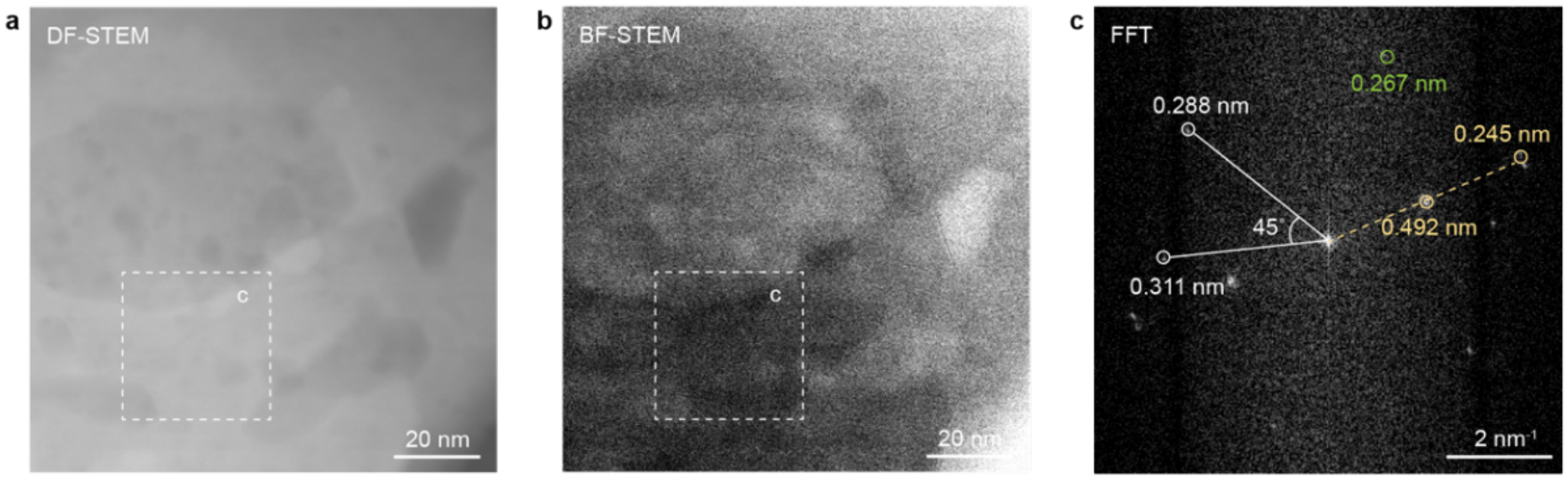

**Fig. S11.** Local FFT analysis of a magnetite particle during oxidation in $O_2$ at 500 °C within the semi-open cell. (a-b) DF-STEM and corresponding BF-STEM images of the particle shown in Figure 4d of the main text. The dashed box outlines the region used for FFT analysis in (c). (c) The reflections highlighted in yellow have a d-spacings of 0.492 and 0.245 nm and are indexed as magnetite {111} and {222}, respectively. The spots at 0.288 nm and 0.311 nm, separated by 45°, are consistent with tetragonal maghemite. An additional spot at 0.267 nm is consistent in spacing with hematite {104}.

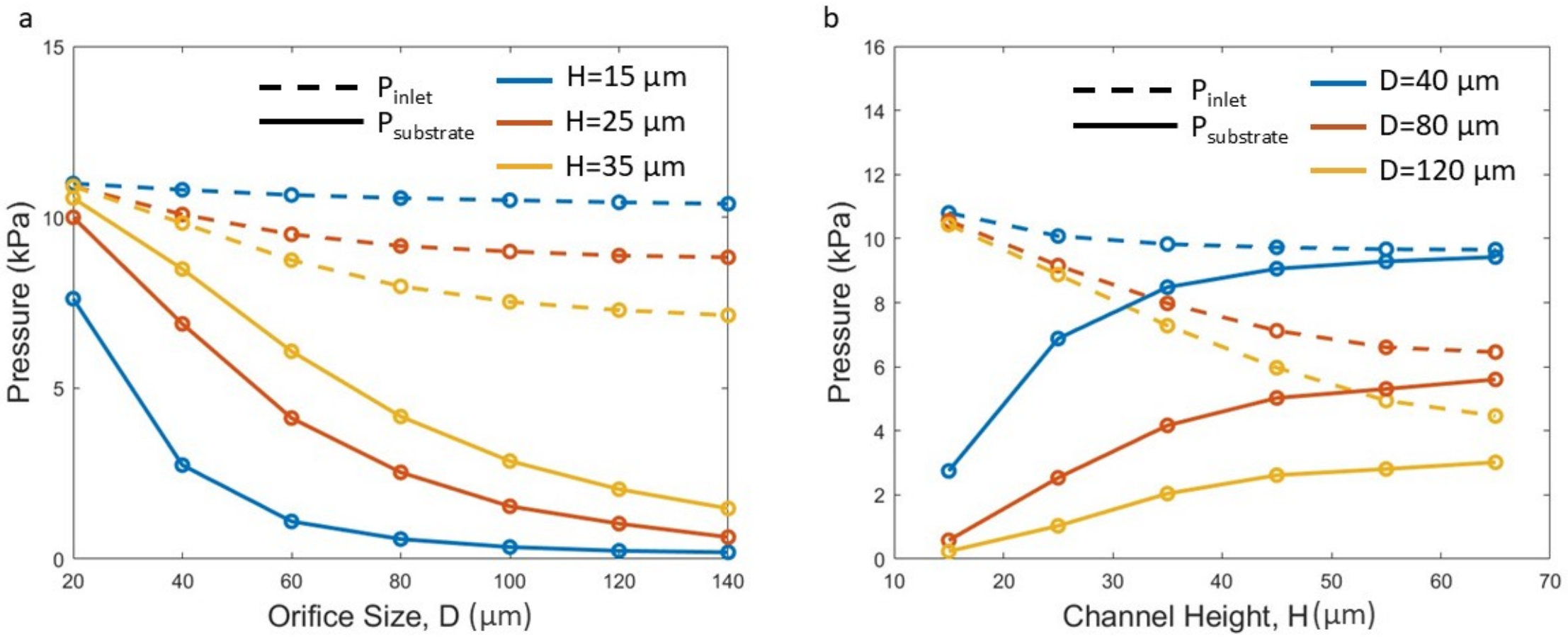

**Fig. S12.** Dependence of sample-surface pressure and inlet pressure drop on semi-open cell geometry. (a) Simulated sample-surface pressure and inlet pressure drop as a function of orifice size for three channel height. (b) Simulated sample-surface pressure and inlet pressure drop as a function of channel height for three orifice size. The gas flow rate is fixed at 1 sccm.

# Acknowledgements

This material is based upon work supported by the Under Secretary of War for Research and Engineering under Air Force Contract No. FA8702-15-D-0001 or FA8702-25-D-B002. Any opinions, findings, conclusions or recommendations expressed in this material are those of the author(s) and do not necessarily reflect the views of the Under Secretary of War for Research and Engineering. © 2026 Massachusetts Institute of Technology. Delivered to the U.S. Government with Unlimited Rights, as defined in DFARS Part 252.227-7013 or 7014 (Feb 2014). Notwithstanding any copyright notice, U.S. Government rights in this work are defined by DFARS 252.227-7013 or DFARS 252.227-7014 as detailed above. Use of this work other than as specifically authorized by the U.S. Government may violate any copyrights that exist in this work.